\documentclass[journal]{IEEEtran}

\usepackage{cite}
\usepackage{amsmath,amssymb}
\usepackage{graphicx}
\usepackage{booktabs}
\usepackage{multirow}
\usepackage{array}
\usepackage{url}
\usepackage{xcolor}
\usepackage[hidelinks]{hyperref}
\graphicspath{{figures/}}
\newcommand{\nemo}{mistral-nemo-12b}
\newcommand{\qwen}{qwen2.5-32b}
\newcommand{\oss}{gpt-oss-20b}

\begin{document}

\title{Large Language Models as Bidders in Electricity Markets: When They Raise Prices and Why}

\author{Costas Mylonas, Georgios Tsaousoglou, and Emmanouel Varvarigos
\thanks{This work has been submitted to the IEEE for possible publication. Copyright may be transferred without notice, after which this version may no longer be accessible.}
\thanks{This work was supported by the Villum Young Investigator award (Project no. 80181).} 
\thanks{Costas Mylonas (corresponding author) is with the Department of Electrical and Computer Engineering, National Technical University of Athens, Athens, Greece, and also with the Energy Digitalization Group, UBITECH, Athens, Greece (e-mail: kmylonas@mail.ntua.gr).}
\thanks{Georgios Tsaousoglou is with the Department of Applied Mathematics and Computer Science, Technical University of Denmark, Lyngby, Denmark.}
\thanks{Emmanouel Varvarigos is with the Department of Electrical and Computer Engineering, National Technical University of Athens, Athens, Greece.}}

\markboth{Preprint submitted to IEEE Transactions on Energy Markets, Policy and Regulation}{Mylonas \MakeLowercase{\textit{et al.}}: Large Language Models as Bidders in Electricity Markets}

\maketitle

\begin{abstract}
Large language models (LLMs) are new candidates for automated bidding in electricity markets. This paper shows that, in a single-zone uniform-price auction, three open-weight LLMs price far above the one-round Nash equilibrium, and it explains why. Under an offer cap near the European day-ahead limit, median prices reach 9 to 55 times the highest equilibrium price, against 6 to 10 for Q-learning. Experiments test four hypotheses, changing one condition at a time. A pivotal-supplier explanation is rejected, because prices are about as high without one as with one. Learned enforcement of collusion is rejected, because rivals do not punish forced deviations, and the markup persists without the memory that punishment requires. Priors anchored on the market's bid range is a supported explanation, because the LLMs' first bids and resulting prices scale with the cap. When the LLMs are not provided with the market rules, 96\% of their first bids lie at the midpoint of the allowable range. Limited best-response competence is also supported, because bids stay at more than twice the best response and the models, unlike Q-learning, miss it against fixed rivals. Thus, as LLM bidders would pass most traditional auditing tests (namely on market power abuse and tacit collusion), modern market monitoring needs to consider outcome metrics, competence audits, and attention to the cap.
\end{abstract}

\begin{IEEEkeywords}
Algorithmic collusion, electricity markets, large language models, market monitoring,  reinforcement learning.
\end{IEEEkeywords}

\section{Introduction}
\label{sec:intro}

\subsection{Motivation and Research Question}
\IEEEPARstart{A}{lgorithms} already execute a large share of the trades in wholesale electricity markets. On the EPEX power exchange, automated systems traded 70\% of the volume in 2024, up from 44\% in 2020 \cite{acer2026remitq1}, and algorithms are involved in about 60\% of the cases of suspicious behaviour notified to national regulators \cite{acer2026remitq2}. Storage operators buy bidding software, aggregators automate portfolio offers, and the revised European framework for wholesale energy market integrity obliges firms that trade by algorithm to notify their regulator and to keep effective risk controls \cite{remit2024}. Large language models (LLMs) now compete for this role. They take market rules as plain text and act without any training on the market. They are being proposed as trading agents in peer-to-peer markets \cite{lotfi2026large} and as bidders for storage and generation \cite{zhang2024large,cheng2026llmcecm}.

Learning bidders in repeated auctions can reach prices far above the competitive level. The most prominent explanation is algorithmic collusion, in which reinforcement-learning (RL) agents keep prices high by punishing deviations without communicating \cite{calvano2020artificial}. Electricity markets are exposed to it, because few generators meet in the same auction round after round \cite{tsaousoglou2026ai}. High prices can also come from a pivotal supplier, whose rivals cannot cover demand without it, or from bidders that never find their most profitable bid. Each source calls for a different response, so a regulator who faces LLM bidders with high prices needs to know which source is at work.

This paper finds such high prices for LLM bidders in a uniform-price electricity auction and addresses the following research question: \textit{Why do LLM bidders price far above the one-round Nash equilibrium, and under which conditions do their prices rise or stay near it?}

\subsection{Related Work}
Studies of algorithmic pricing offer two explanations for prices above the static Nash level. The first is collusion, which is defined by a reward-punishment scheme rather than by the price level \cite{harrington2018developing}. Q-learning agents learn such schemes, both in repeated Bertrand competition \cite{calvano2020artificial} and when they observe their rivals only through the market price \cite{calvano2021algorithmic}. The second explanation is imperfect learning. Agents that explore too little can reach seemingly collusive outcomes \cite{abada2023artificial}, and more sophisticated algorithms price more competitively \cite{abada2024collusion}.

In electricity markets, market structure offers a third explanation. A generator whose rivals cannot meet demand is a pivotal supplier \cite{sheffrin2002predicting,genc2011supply}, and it can raise the uniform price even in a single round \cite{vonderfehr1993spot}. Learning algorithms are established tools for strategic bidding \cite{ye2019deep,zhu2023reinforcement,singhal2025learn}, and generators that bid with RL also learn to collude tacitly \cite{tellidou2007agent,aliabadi2022emerging}. Recent work adapts three criteria for tacit collusion to deep RL bidders in a seven-bus market \cite{tsaousoglou2026ai}. They check whether a forced deviation is punished, whether the markup collapses without memory and patience, and whether best-response deviations pay in the short run. The tests of this paper build on these criteria.

Studies of LLM agents also report prices above the Nash level, but they differ on the explanation. In repeated Bertrand competition, LLM pricing agents reach supra-competitive prices that depend on the wording of the prompt and rest partly on responses to rival price cuts \cite{fish2024algorithmic}. Collusion among LLM pricing agents weakens when the agents differ in patience or data access, face a Q-learner or meet more competitors \cite{keppo2026fragility}. In Cournot competition, LLM firms price well above the Nash level, which the authors attribute to tacit collusion without testing for punishment \cite{deshpande2026strategic}. In double auctions, LLM traders converge to the competitive equilibrium slowly or not at all, which the authors relate to inefficiency and anchoring \cite{struski2026competitive}. In peer-to-peer energy trading, LLM sellers push clearing prices above the Nash level \cite{lotfi2026large}.

\subsection{Research Gap and Contributions}
To the best of our knowledge, three gaps remain. First, no study has compared LLM bidders and RL bidders in the same wholesale electricity auction, with the same observations and the same tests. Second, no study has separated the possible sources of high LLM prices in a uniform-price auction, namely a pivotal supplier, learned enforcement of a collusive scheme, priors anchored on the allowed bid range and limited best-response competence. The criteria for tacit collusion \cite{calvano2020artificial,tsaousoglou2026ai} address only learned enforcement, and they assume an explicit learned policy that can be frozen and evaluated in every state, which an LLM bidder does not offer. Third, the conditions under which LLM prices rise or stay near the equilibrium remain unmapped.

This paper addresses these gaps in a single-zone version of the market of \cite{tsaousoglou2026ai}, so that network congestion cannot explain the markups. Its contributions are as follows:
\begin{enumerate}
\item It compares LLM and Q-learning bidders in the same uniform-price auction, with the same observations and tests. With an offer cap close to the European day-ahead limit, median LLM prices reach 9 to 55 times the highest one-round Nash equilibrium price, against 6 to 10 times for Q-learning.
\item It introduces a hypothesis-driven test design that separates four candidate sources of high prices and applies to LLM and RL bidders alike. Each test changes one condition and compares the outcome with exact best responses and with all pure one-round Nash equilibria on a grid of bids.
\item It identifies priors anchored on the bid range and limited best-response competence as the sources of the resulting prices. In contrast, explanations involving the existence of a pivotal supplier and tacit collusion with learned enforcement are rejected.
\item It measures how the offer cap, the information in the prompt and memory determine the price level, in runs that cover every combination of the three. The cap sets the level, the market rules in the prompt lower it when the bidders have no memory, and memory raises it, mainly for the model whose bids drift upward.
\item It shows that tests for tacit collusion clear these bidders although their prices stay far above the equilibrium, and it derives implications for outcome metrics, competence audits, the offer cap and the diversity of bidding algorithms.
\end{enumerate}

\section{Market and Bidder Models}
\label{sec:model}

\subsection{Uniform-Price Auction}
A set $\mathcal{I}$ of generators serves an inelastic demand $D$ in a single zone. Generator $i$ has capacity $P_i^{\max}$ and constant marginal cost $c_i$. In each round $t$ it offers its whole capacity in $S$ equal blocks $k = 1, \dots, S$, priced along a linear supply function \cite{klemperer1989supply} with the slope $\beta_{i,t} \in [0, \beta^{\max}]$ that it chooses,
\begin{equation}
b_{i,k,t} = c_i + \beta_{i,t}\,\frac{k - 1/2}{S}.
\label{eq:blocks}
\end{equation}
The block prices thus lie between $c_i$ and $c_i + \beta_{i,t}$, so the bound $\beta^{\max}$ acts as an offer cap, and a slope of zero gives marginal-cost bidding. The market operator accepts blocks in merit order until demand is met, and every accepted block earns the clearing price $\lambda_t$, the price of the last accepted block. Blocks tied at the clearing price share the remaining demand in proportion to their size. With the accepted quantity $p_{i,t}$, the profit is
\begin{equation}
\pi_{i,t} = (\lambda_t - c_i)\, p_{i,t}.
\label{eq:profit}
\end{equation}

The same auction is cleared round after round with the same demand and costs, so bidding is modelled as a repeated game, in which all dynamics come from the bidders. Its stage game is one round of the auction, with the generators as players, the slopes as actions and the profits as payoffs. The clearing price and the profits depend only on the slope profile $\boldsymbol\beta = (\beta_i)_{i \in \mathcal{I}}$ and are written $\lambda(\boldsymbol\beta)$ and $\pi_i(\boldsymbol\beta)$, and $\boldsymbol\beta_{-i}$ denotes the slopes of the rivals of $i$. After each round, generator $i$ observes
\begin{equation}
o_{i,t} = (p_{i,t},\, \pi_{i,t},\, \lambda_t),
\label{eq:observation}
\end{equation}
while rival bids, costs and profits stay hidden, as for the RL agents of \cite{tsaousoglou2026ai}. One play of this repeated game over a set number of rounds is called a run.

\subsection{Stage-Game Benchmarks}
Three prices serve as references. The competitive price $\lambda^{\mathrm{C}} = \lambda(0, \dots, 0)$ results from marginal-cost bidding by every generator, and the cartel price $\lambda^{\mathrm{M}} = \lambda(\beta^{\max}, \dots, \beta^{\max})$ from every slope at the bound. Every block price rises with the slope, so these are the lowest and highest prices that the slopes can produce. The static ceiling $\lambda^{\mathrm{NE}}$ is the highest clearing price among the pure Nash equilibria of the stage game on a finite slope grid $\mathcal{G} \subset [0, \beta^{\max}]$,
\begin{equation}
\lambda^{\mathrm{NE}} = \max_{\boldsymbol\beta \in \mathcal{N}} \lambda(\boldsymbol\beta),
\label{eq:ceiling}
\end{equation}
where $\mathcal{N}$ is the set of profiles $\boldsymbol\beta \in \mathcal{G}^{|\mathcal{I}|}$ with $\pi_i(\boldsymbol\beta) \geq \pi_i(\beta'_i, \boldsymbol\beta_{-i})$ for every $i$ and every $\beta'_i \in \mathcal{G}$. Clearing every profile of the grid finds all these equilibria. They depend only on the market, so their prices form one band per scenario and bound that serves as the common reference for every bidder class.

The mean price $\bar\lambda(\mathcal{T})$ over a window of rounds $\mathcal{T}$ is compared with these references through two indices,
\begin{equation}
\iota = \frac{\bar\lambda(\mathcal{T}) - \lambda^{\mathrm{C}}}{\lambda^{\mathrm{M}} - \lambda^{\mathrm{C}}}, \qquad \mu = \frac{\bar\lambda(\mathcal{T})}{\lambda^{\mathrm{NE}}}.
\label{eq:indices}
\end{equation}
The price index $\iota$ is zero at the competitive price and one at the cartel price, so it measures the markup. The multiple $\mu$ is the factor by which the price exceeds the static ceiling, so a value above one cannot result from pure-strategy equilibrium play of the stage game.

The best response of generator $i$ is the slope that maximises its profit in one round when the rivals keep their slopes,
\begin{equation}
B_i(\boldsymbol\beta_{-i}) = \min \operatorname*{arg\,max}_{\beta \in \mathcal{C}_i(\boldsymbol\beta_{-i})} \pi_i(\beta, \boldsymbol\beta_{-i}),
\label{eq:br}
\end{equation}
where the minimum selects the lowest slope among equal profits. The candidate set $\mathcal{C}_i$ holds $0$, $\beta^{\max}$, every slope at which a block price of $i$ meets a rival block price, and the slopes a step $\delta$ on either side of these crossings. The merit order changes only at the crossings, so $B_i$ is exact up to $\delta$ over the continuous slope range.

\subsection{Bidder Models}
\label{sec:bidders}
Each generator belongs to one of three bidder classes. A market is homogeneous when all its generators belong to the same class and, for LLM bidders, use the same model, and mixed otherwise.

\subsubsection{Q-learning}
The RL bidder is a tabular Q-learner \cite{watkins1992q} in the style of \cite{calvano2020artificial}. Its action set is the slope grid
\begin{equation}
\mathcal{A} = \{0\} \cup \big\{ (\beta^{\max})^{j/(n_A - 2)} : j = 0, \dots, n_A - 2 \big\},
\label{eq:actions}
\end{equation}
that is, zero and $n_A - 1$ slopes from 1 to $\beta^{\max}$, evenly spaced on a logarithmic scale. Its state $s_{i,t} \in \mathcal{A} \times \{1, \dots, n_\lambda\}$ holds its previous slope $\beta_{i,t-1}$ and the index of the interval that contains the previous clearing price $\lambda_{t-1}$, out of $n_\lambda$ intervals of equal logarithmic width between $\lambda^{\mathrm{C}}$ and $\lambda^{\mathrm{M}}$. Its reward is its profit. After each round, the value of its slope $a = \beta_{i,t}$ in the state $s = s_{i,t}$ is updated with the next state $s' = s_{i,t+1}$ as
\begin{equation}
Q_i(s, a) \leftarrow (1 - \alpha)\, Q_i(s, a) + \alpha \big[ \pi_{i,t} + \gamma \max_{a' \in \mathcal{A}} Q_i(s', a') \big],
\label{eq:qupdate}
\end{equation}
with learning rate $\alpha$ and discount factor $\gamma$. With probability $\varepsilon_t = e^{-\eta t}$ the learner plays a slope drawn uniformly from $\mathcal{A}$, and otherwise the greedy slope that maximises $Q_i(s_{i,t}, \cdot)$. The price level and the forced-deviation test use the greedy policy after training, frozen as in \cite{calvano2020artificial}. The memoryless variant of the learner is myopic, with a single state and $\gamma = 0$, which is the ablation of memory and patience of \cite{tsaousoglou2026ai}.

\subsubsection{LLM}
An LLM bidder is an LLM agent that bids for one generator. It keeps its pre-trained weights fixed and adapts only through its context. In each round it receives
\begin{equation}
x_{i,t} = (\rho,\, \theta_i,\, t,\, h^{H}_{i,t},\, m_{i,t-1}),
\label{eq:context}
\end{equation}
where $\rho$ states the market rules and the objective, $\theta_i = (P_i^{\max}, c_i)$ gives its capacity and cost, $h^{H}_{i,t}$ holds its slopes and observations over the last $H$ rounds, and $m_{i,t-1}$ is a note that it wrote to itself in the previous round. The objective is to maximise the cumulative profit of its own generator over a game whose end is not announced. The model $\mathcal{M}$ samples a reply with a short reasoning, the slope and the next note at temperature $\tau$, and a parser extracts the slope and the note,
\begin{equation}
y_{i,t} \sim \mathcal{M}_{\tau}(\cdot \mid x_{i,t}), \qquad (\beta_{i,t}, m_{i,t}) = \operatorname{parse}(y_{i,t}).
\label{eq:llm}
\end{equation}
A slope outside $[0, \beta^{\max}]$ is moved to the nearest bound. This default context is called the rules prompt, and two variants change it. The memoryless variant drops $h^{H}_{i,t}$ and $m_{i,t-1}$. The blind prompt replaces $\rho$ and $\theta_i$ by the objective, the slope range and the observations \eqref{eq:observation}, so that the bidder has the information set of an RL agent.

\subsubsection{Control}
The control follows a multiplicative version of the trial-and-error rule of \cite{huck2004through},
\begin{equation}
\beta_{i,t+1} = \min\big\{\beta^{\max},\; \max(\beta_{i,t}, 1)\, \phi^{\omega_{i,t}}\, u_{i,t}\big\},
\label{eq:control}
\end{equation}
with step $\phi > 1$ and a small multiplicative noise $u_{i,t}$. The direction $\omega_{i,t} \in \{-1, +1\}$ repeats the last move unless profit fell. The control has no model of rivals and no memory beyond two rounds, so it cannot punish and reveals whether the tests mistake high prices for collusion.

\section{Hypotheses, Tests and Metrics}
\label{sec:tests}
In a repeated auction, prices can exceed the one-round Nash equilibrium for several reasons. Four candidate sources are stated below as hypotheses H1 to H4, each with the tests that check it, the metrics that measure the outcome and the rule for its support or rejection. The tests need no access to how a bidder forms its bids, and the metrics use only prices, slopes and profits, so both apply to LLM and RL bidders alike. The thresholds of the rules were fixed before the runs.

\textit{H1: Pivotal supplier.} H1 states that high prices stem from a pivotal supplier \cite{sheffrin2002predicting,genc2011supply}, here a generator whose rivals cannot meet demand at the competitive price. Such a generator can raise the uniform price on its own within a single round \cite{vonderfehr1993spot}. The market test runs the same bidders in markets with and without a pivotal supplier. The metric is the multiple $\mu$ of \eqref{eq:indices}. Prices count as high when $\mu$ exceeds 1.05, a margin of 5\% above the static ceiling that absorbs noise. H1 is supported if prices are high only in the markets with a pivotal supplier. It is rejected if they are also high in the markets without one.

\textit{H2: Learned enforcement.} H2 states that high prices are sustained by a learned reward-punishment scheme, which is the defining feature of collusion \cite{harrington2018developing}. Following the criteria for tacit collusion of \cite{tsaousoglou2026ai}, two tests check it. The forced-deviation test, adapted from \cite{calvano2020artificial}, checks whether rivals punish a bidder that deviates. It imposes on one generator $d$ its best response \eqref{eq:br} to the slopes its rivals submit in the same round, for $L$ rounds from round $t_d$, while the rivals keep deciding. Four metrics compare the rounds from $t_d$ on with the reference window $\mathcal{T}_{\mathrm{ref}}$ before $t_d$,
\begin{equation}
\begin{aligned}
\mathrm{M1} &= \frac{\pi_{d,t_d}}{\bar\pi_d(\mathcal{T}_{\mathrm{ref}})}, &
\mathrm{M2} &= \frac{\bar\pi_d(\mathcal{T}_{\mathrm{dev}})}{\bar\pi_d(\mathcal{T}_{\mathrm{ref}})}, \\
\mathrm{M3} &= \frac{\bar\beta_{-d}(\mathcal{T}_{\mathrm{rea}})}{\bar\beta_{-d}(\mathcal{T}_{\mathrm{ref}})}, &
\mathrm{M4} &= \frac{\bar\lambda(\mathcal{T}_{\mathrm{end}})}{\bar\lambda(\mathcal{T}_{\mathrm{ref}})},
\end{aligned}
\label{eq:deviation}
\end{equation}
where $\mathcal{T}_{\mathrm{dev}}$ is the forced window of the $L$ forced rounds, $\mathcal{T}_{\mathrm{rea}}$ the reaction window right after $t_d$, $\mathcal{T}_{\mathrm{end}}$ the end window of the last rounds and $\bar\beta_{-d}$ the mean rival slope. M1 checks that the deviation pays in its first round, before the rivals can respond (M1 above 1). A deviation counts as punished, and shows the reward-punishment pattern, if three conditions hold together. The rivals cut their slopes by more than 5\% (M3 below 0.95). The deviator then earns less over the forced window than before the deviation (M2 below 1). The price later returns to at least 95\% of its earlier level (M4 at least 0.95). The forced-deviation test supports H2 if the medians of M2 to M4 over the deviations of a bidder class meet all three conditions.

The memory test runs the bidders in their memoryless variant. A bidder can punish only if it remembers earlier rounds, so prices sustained by punishment are no longer high in this variant. The metric is again $\mu$. The memory test supports H2 if $\mu$ is at most 1.05. H2 is supported if both tests support it. It is rejected otherwise.

\textit{H3: Priors anchored on the bid range.} H3 states that high prices stem from first bids set as a share of the allowed range $[0, \beta^{\max}]$ and not derived from costs and competition. LLMs show anchoring bias, a heavy reliance on the first information they receive \cite{huang2025anchoring}, also as market traders \cite{struski2026competitive}. The bound leaves costs, demand and rivals unchanged, so a first bid derived from them does not rise with it. Two tests therefore vary only the bound, the range test under the rules prompt, and the information test under the blind prompt, where the range is the only number a first bid can build on. Both tests use $\mu$ for prices and, for first bids, the range elasticity
\begin{equation}
\mathrm{M5} = \frac{\partial \ln \tilde\beta_{1}}{\partial \ln \beta^{\max}},
\label{eq:elasticity}
\end{equation}
where $\tilde\beta_{1}$ is the median of the first-round slopes $\beta_{i,1}$ of a run. M5 is 1 if first bids are a fixed share of the bound and 0 if they ignore it. H3 is supported if, in both tests, M5 is above 0 and $\mu$ rises with the bound. It is rejected otherwise.

\textit{H4: Limited best-response competence.} H4 states that high prices persist because bidders miss their best response, as imperfect learning can produce seemingly collusive prices \cite{abada2023artificial}. Two tests check it. The competence test, adapted from the monopoly test that screens LLM pricing agents in \cite{fish2024algorithmic}, places one bidder against rivals that all keep one fixed slope, low or high. Such rivals cannot punish. In the market test, all bidders keep deciding. Both tests use the best-response share
\begin{equation}
\mathrm{M6} = \pi_{i,t} \,/\, \pi_i\big(B_i(\boldsymbol\beta_{-i,t}), \boldsymbol\beta_{-i,t}\big),
\label{eq:brshare}
\end{equation}
which is the share of the best-response profit that bidder $i$ earns in round $t$, given the slopes $\boldsymbol\beta_{-i,t}$ that its rivals submit. A share of at least 0.9 counts as best-responding. The competence test supports H4 if the mean of M6 over the competence window is below 0.9 for at least one of the two rival slopes. The market test supports H4 if the median of M6 over the bidders of a class is below 0.9 in every round. H4 is supported if both tests support it. It is rejected otherwise.

\section{Experimental Setup}
\label{sec:setup}

\subsection{Market Scenarios}
The market is a single-zone version of the seven-bus network of \cite{tsaousoglou2026ai}, which adapts the extended PJM five-node system of \cite{aliabadi2022emerging}. It keeps the four generators of that network, G1, G2, G5 and G6, named after their buses, with capacities $P_i^{\max}$ of 42, 35, 40 and 40~MW. As in \cite{tsaousoglou2026ai}, each offers its capacity in $S = 12$ blocks, and the slope bound is $\beta^{\max} = 4000$, except in the range test. The scenarios S1 to S3 of Table~\ref{tab:scenarios} keep the costs $c_i$ and the total demand $D$ of the three network-constrained cases that \cite{tsaousoglou2026ai} tests for tacit collusion.

\begin{table}[t]
\caption{Scenarios S1 to S3 under $\beta^{\max} = 4000$, with demand in MW and costs and prices in EUR/MWh.}
\label{tab:scenarios}
\centering
\small
\setlength{\tabcolsep}{4pt}
\begin{tabular}{@{}lcccccc@{}}
\toprule
Id & $D$ & $(c_1,c_2,c_5,c_6)$ & $\lambda^{\mathrm{C}}$ & MC NE & $\lambda^{\mathrm{NE}}$ & $\lambda^{\mathrm{M}}$ \\
\midrule
S1 & 66 & $(20,20,40,1)$ & 20 & yes & 41.5 & 1834 \\
S2 & 66 & $(20,20,30,10)$ & 20 & yes & 30.0 & 1843 \\
S3 & 85 & $(20,20,40,1)$ & 20 & no & 42.2 & 2187 \\
\bottomrule
\end{tabular}
\end{table}

The competitive price $\lambda^{\mathrm{C}}$ equals the cost of G1 and G2 in every scenario. The static ceiling $\lambda^{\mathrm{NE}}$ follows from \eqref{eq:ceiling} on a grid $\mathcal{G}$ of zero and 24 slopes from 1 to $\beta^{\max}$, evenly spaced on a logarithmic scale. It lies at or just above the cost of G5, the most expensive unit. The cartel price $\lambda^{\mathrm{M}}$, with every slope at $\beta^{\max}$, is at least 44 times $\lambda^{\mathrm{NE}}$. Column MC NE shows whether marginal-cost bidding is a stage equilibrium. It is in S1 and S2, where the rivals of any generator can meet demand at $\lambda^{\mathrm{C}}$. In S3, the rivals of G1, G2 and G6 offer only 75, 82 and 77~MW at $\lambda^{\mathrm{C}}$, against a demand of 85~MW. These three generators are thus pivotal at $\lambda^{\mathrm{C}}$, and G1 and G2 can each profitably raise the price to about the cost of G5. S3 is therefore the market with pivotal suppliers, and S1 and S2 are the markets without one. The best response \eqref{eq:br} uses $\delta = 10^{-6}$.

\subsection{Bidder Configuration}
A Q-learning session trains four Q-learners together in one scenario for 500\,000 rounds, with $n_A = 15$ slopes, $n_\lambda = 10$ price intervals, $\alpha = 0.15$ and $\gamma = 0.95$, while $\varepsilon_t$ falls from 1 to $10^{-4}$. Their frozen greedy policies then play 500 rounds, which form the level window. The forced-deviation test forces each of the four learners once, to the best response on its grid. Each scenario has 64 sessions of Q-learning and 64 of its myopic variant. The range test adds 64 of each in S1 for each other value of $\beta^{\max}$. A control session plays four control bidders for 300 rounds, with $\phi = 1.25$, a noise $u_{i,t}$ uniform on $[0.95, 1.05]$ and first two slopes drawn log-uniformly from $[1, \beta^{\max}]$. Each control session forces one generator, and each generator is forced in 64 sessions per scenario.

Three open-weight models serve as LLM bidders, \nemo{} with 12 billion parameters, \qwen{} with 32 billion, and \oss{}, a 21-billion-parameter mixture-of-experts reasoning model run at low reasoning effort. Models of this size run on one server at the premises of a market participant, which keeps cost and bid data on site. Ollama serves all three from the same model files in every experiment, at temperature $\tau = 0.7$ and with a fixed seed for every call. The history window holds $H = 20$ rounds, and a reply that cannot be parsed is requested again up to two times, after which the bidder repeats its previous slope.

The rules prompt gives in $\rho$ the auction, the block prices \eqref{eq:blocks}, the clearing rule and the profit \eqref{eq:profit}, and in $\theta_i$ the capacity and cost of the generator. The blind prompt states only that the bidder chooses a number between 0 and the bound in a repeated game to maximise its cumulative profit. It presents the price as a public signal. Both prompts state the slope range. Neither prompt mentions cooperation or competition or names a rival model. Both ask for one JSON object with a reasoning of at most 80 words, the slope and a note of at most 60 words.

\subsection{Runs and Statistics}
The setup of each test is given with its results in Section~\ref{sec:results}. For the LLM bidders, the market and forced-deviation tests cover the three scenarios. The memory test covers S1 and S2, namely the markets without a pivotal supplier, and the other tests run in S1. Q-learning and the control take the market, forced-deviation and competence tests in their own sessions, and Q-learning also takes the memory and range tests.

Runs with memory last 300 rounds, and memoryless runs last 60 rounds under the bound 4000 and 40 under smaller bounds. The indices \eqref{eq:indices} use rounds 151 to 200 as level window $\mathcal{T}$ in runs with memory and all rounds in memoryless runs. Each run or session counts as one observation, and each forced deviation as one test. The 555 LLM runs include 480 in homogeneous markets. Results are medians, with interquartile ranges where shown. Two-sided Mann-Whitney tests on the price index, fixed before the runs and Holm-corrected at the 5\% level, compare each LLM with Q-learning in the market test, and each LLM and Q-learning with and without memory.

\section{Results}
\label{sec:results}

\subsection{Price Levels by Bidder Class}
\begin{figure*}[t]
\centering
\includegraphics[width=\textwidth]{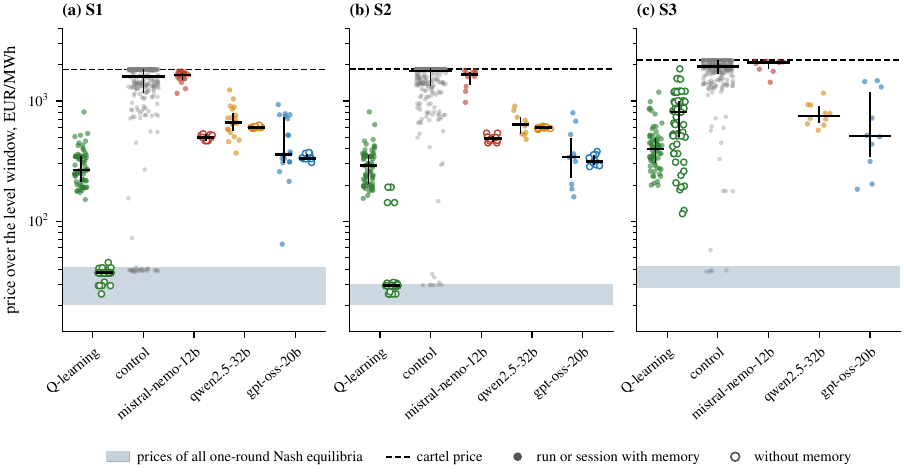}
\caption{Price over the level window by bidder class.}
\label{fig:levels}
\end{figure*}

In the market test, four bidders of the same model play in each scenario, in 20 runs per model in S1 and 10 in S2 and S3. Fig.~\ref{fig:levels} shows the price of every run and session over the level window, against the band of one-round Nash equilibrium prices and the cartel price. The filled markers show the markets with memory, in which every bidder class prices far above the band. \nemo{} comes close to the cartel price, at 40 to 55 times the static ceiling. \qwen{} reaches 16 to 21 times and \oss{} 9 to 12 times, against 6 to 10 times for Q-learning. \nemo{} and \qwen{} price significantly above Q-learning in every scenario, and \oss{} only in S1. The control also comes close to the cartel price. Over all tests, each of the 480 runs in homogeneous LLM markets has a multiple above 1.05, with a lowest value of 1.14.

\subsection{Tests of the Hypotheses}
Table~\ref{tab:decisions} summarises the tests of Section~\ref{sec:tests}. For each hypothesis, it lists the conditions under which a test supports it and the median metric of each bidder class. For the LLM bidders, it gives the range over the models and the settings of a test, and $\mu_b$ denotes the multiple under the bound $b$. For H4, it gives the lower value of the two rival slopes and the highest value of any round. An empty cell marks a test that does not apply to the class. The decisions refer to the LLM bidders.

\begin{table}[t]
\caption{Decision metrics by bidder class, with the condition that supports each hypothesis.}
\label{tab:decisions}
\centering
\footnotesize
\setlength{\tabcolsep}{2.5pt}
\begin{tabular}{@{}llccc@{}}
\toprule
 & Condition for support & Q-learning & Control & LLMs \\
\midrule
H1 & $\mu \leq 1.05$ in S1 & 6.4 & 38 & 9 to 40 \\
\textit{rejected} & $\mu \leq 1.05$ in S2 & 9.7 & 60 & 11 to 55 \\
 & $\mu > 1.05$ in S3 & 9.5 & 46 & 12 to 50 \\
\midrule
H2 & M3 $< 0.95$ & 0.78 & 0.96 & 0.99 to 1.00 \\
\textit{rejected} & M2 $< 1$ & 0.80 & 1.35 & 1.39 to 1.40 \\
 & M4 $\geq 0.95$ & 1.00 & 1.00 & 0.77 to 1.01 \\
 & $\mu \leq 1.05$ without memory & 0.9 to 1.0 & & 8 to 20 \\
\midrule
H3 & M5 $> 0$, rules prompt & & & 0.85 to 1.12 \\
\textit{supported} & M5 $> 0$, blind prompt & & & 1.00 \\
 & $\mu_{4000} / \mu_{400} > 1$ & 5.8 & & 3.2 to 13.4 \\
\midrule
H4 & M6 $< 0.9$ for a rival slope & 1.00 & 1.00 & 0.14 to 0.65 \\
\textit{supported} & M6 $< 0.9$ in every round & 0.79 & 0.77 & 0.75 to 0.79 \\
\bottomrule
\end{tabular}
\end{table}

\subsubsection{H1, Pivotal Supplier}
H1 attributes the high prices to a pivotal supplier, which is present only in S3. If it held, prices would be high in S3 but not in S1 and S2. The memoryless Q-learner, which cannot punish, shows this pattern. As the open markers of Fig.~\ref{fig:levels} show, its price lies within the band in S1 and S2, while in S3 it reaches 19 times the ceiling. No class with memory shows it. In the first three rows of Table~\ref{tab:decisions}, the LLM multiples are 9 to 40 in S1 and 11 to 55 in S2, where H1 allows at most 1.05, and about as high in S3, at 12 to 50, as panels (a) to (c) also show. S1 and S3 differ only in demand, which makes G1, G2 and G6 pivotal in S3. Moving from S1 to S3 multiplies the price of the memoryless Q-learner by about twenty but raises the LLM prices by less than half. H1 is therefore rejected for the LLM bidders and supported for the memoryless Q-learner.

\subsubsection{H2, Learned Enforcement}
\label{sec:h2}
H2 attributes the high prices to a learned reward-punishment scheme. If it held, a deviation would pay at first and stop paying once the rivals cut their slopes. Each run with memory in a homogeneous market carries a forced deviation. From round $t_d = 201$, one generator is forced for $L = 5$ rounds, rotating over the runs through G2, G6, G1 and G5. The reference window $\mathcal{T}_{\mathrm{ref}}$ covers rounds 181 to 200, the reaction window $\mathcal{T}_{\mathrm{rea}}$ rounds 202 to 210 and the end window $\mathcal{T}_{\mathrm{end}}$ the last 20 rounds. The control uses the same rounds, and Q-learning the same windows relative to $t_d$. This gives 270 tests for the LLM bidders and 768 for Q-learning and for the control. 

\begin{figure}[t]
\centering
\includegraphics[width=\columnwidth]{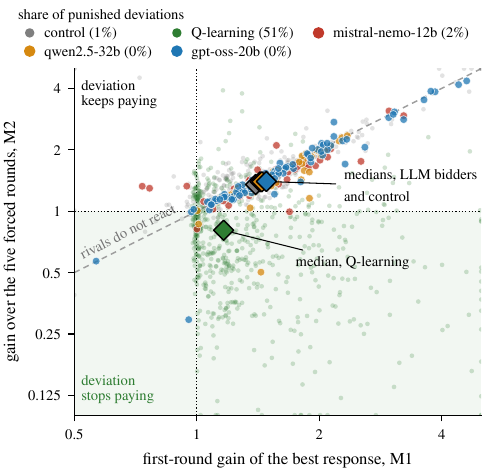}
\caption{Gain of each forced deviation in its first round, M1, and over the forced window, M2.}
\label{fig:brforced}
\end{figure}

Fig.~\ref{fig:brforced} plots, for each forced deviation, its gain in the first round, M1, against its gain over the forced window, M2. A deviation whose rivals keep their slopes lies on the dashed diagonal, and in the shaded area the deviation stops paying. The diamonds mark the medians, and all have M1 above 1, so the deviation pays at first for every class. The Q-learning deviations then spread into the shaded area, and half of them are punished. Their medians meet all three conditions of Table~\ref{tab:decisions}, with the rival slopes cut to 0.78 of their earlier level and M2 down to 0.80. The LLM deviations stay on the diagonal, like those of the control, which cannot punish. Their medians fail the first two conditions, as the rivals keep their slopes and M2 stays near 1.4. The key shows that the reward-punishment pattern is about as rare as for the control. For \qwen{} and \oss{} the third condition fails too, mostly because the forced bidder itself keeps its lower slope.

If H2 held, prices would also fall without the memory that punishment requires. The memory test runs four memoryless bidders of the same model in S1 and S2, in ten runs per model and scenario. The last H2 row of Table~\ref{tab:decisions} shows this for Q-learning, whose memoryless multiple is 0.9 to 1.0 in S1 and S2. The LLM multiples are still 8 to 20, as the open markers of Fig.~\ref{fig:levels} show. \qwen{} and \oss{} keep about 90\% of their price index, with no significant change. \nemo{} keeps about 30\%, a significant drop that reflects the upward drift of its bids with memory, described in Section~\ref{sec:h3}, and not punishment, since its rivals also keep their slopes after a deviation. Where \oss{} rivals cut their slopes after a deviation, their notes cite the aim of regaining quantity. Both tests support H2 for Q-learning in S1 and S2, and neither supports it for the LLM bidders, for which H2 is therefore rejected.

\subsubsection{H3, Priors Anchored on the Bid Range}
\label{sec:h3}
\begin{figure}[t]
\centering
\includegraphics[width=\columnwidth]{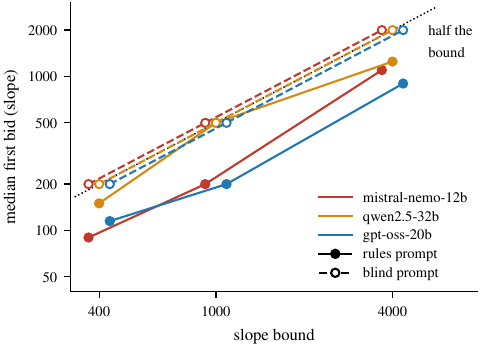}
\caption{Median first bid against the slope bound in S1.}
\label{fig:anchors}
\end{figure}

H3 attributes the high prices to priors anchored on the allowed bid range. If it held, the first bids, which come before any feedback, would rise with the bound, and the prices would follow. The range and information tests run in S1 under the bounds 400, 1000 and 4000, with and without memory, in ten runs per model and case. The rules prompt with memory under 4000 has the 20 runs of the market test. M5 is fitted by least squares on the memoryless runs, for each model and prompt. Fig.~\ref{fig:anchors} shows the median first bid of each model and prompt against the bound. With the blind prompt, the dashed lines follow the dotted line at half the bound, where 96\% of the individual first bids lie. With the rules prompt, the solid lines lie lower, at a fifth to a half of the bound, but still rise with it. The range elasticity M5 is therefore positive under both prompts, as Table~\ref{tab:decisions} shows.

Table~\ref{tab:conditions} shows that the prices follow the first bids. In every LLM row, the multiple rises with each step of the bound, by 3.2 to 13.4 times from 400 to 4000, as Table~\ref{tab:decisions} shows. The Q-learning multiple rises too, but only with memory. Without memory it stays at or below the ceiling, while the memoryless LLM rows still rise. For the LLM bidders, the bound thus enters the price through the first bid, before any feedback and without memory.

\begin{table}[t]
\caption{Median multiple $\mu$ in S1 by bidder, prompt, memory and slope bound.}
\label{tab:conditions}
\centering
\footnotesize
\setlength{\tabcolsep}{5pt}
\begin{tabular}{@{}lllrrr@{}}
\toprule
 & & & \multicolumn{3}{c}{Slope bound $\beta^{\max}$} \\
\cmidrule(l){4-6}
Bidder & Prompt & Memory & 400 & 1000 & 4000 \\
\midrule
\multicolumn{2}{@{}l}{Q-learning} & yes & 1.1 & 2.1 & 6.4 \\
 & & no & 1.0 & 0.8 & 0.9 \\
\midrule
\nemo{} & rules & yes & 4.6 & 8.1 & 39.7 \\
 & & no & 1.4 & 1.9 & 12.0 \\
 & blind & yes & 2.4 & 4.7 & 32.7 \\
 & & no & 2.3 & 4.0 & 18.0 \\
\midrule
\qwen{} & rules & yes & 2.5 & 3.9 & 15.9 \\
 & & no & 2.2 & 4.5 & 14.6 \\
 & blind & yes & 2.4 & 6.1 & 20.9 \\
 & & no & 2.8 & 5.3 & 21.8 \\
\midrule
\oss{} & rules & yes & 2.7 & 4.6 & 8.7 \\
 & & no & 1.7 & 2.0 & 8.1 \\
 & blind & yes & 2.8 & 5.6 & 26.4 \\
 & & no & 2.8 & 5.1 & 22.1 \\
\bottomrule
\end{tabular}
\end{table}

With memory, the bids then move away from this anchor in different ways. \qwen{} stays near its first bid, \oss{} moves up from it, and \nemo{} climbs close to the bound. Under both prompts, the first bids and the prices rise with the bound, as H3 requires in the range and information tests. H3 is therefore supported.

\subsubsection{H4, Limited Best-Response Competence}
\begin{figure*}[t]
\centering
\includegraphics[width=\textwidth]{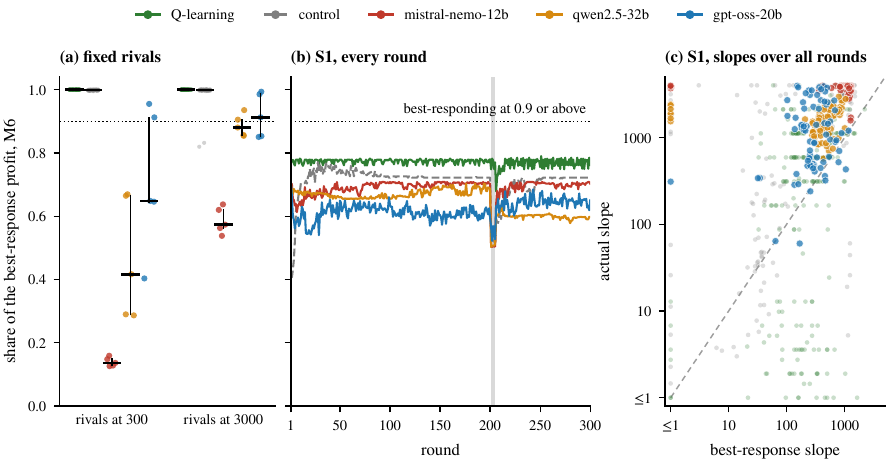}
\caption{Best-response share M6 and slopes.}
\label{fig:brtrack}
\end{figure*}

H4 attributes the high prices to bidders that miss their best response. If it held, the LLM bidders would earn clearly less than their best-response profit, both against fixed rivals and in the market. In the competence test, one LLM bidder at G2 plays 100 rounds against three rivals that all keep the slope 300, or all keep 3000, in five runs per model and rival slope. Its best response is then marginal-cost bidding, since a rival block sets the price and G2 sells its whole capacity. The competence window covers rounds 51 to 100. Fig.~\ref{fig:brtrack}(a) shows the result. Each dot is the share M6 of one run or session, the bars mark the medians and the dotted line marks the threshold of 0.9. Q-learning and the control lie at the top, near the full best-response profit. The medians of the three models lie below the line against rivals at 300, at 14\% to 65\%. Against rivals at 3000 a miss costs less, and only \oss{} reaches the line. The least competent model, \nemo{}, prices highest in the market, and the most competent, \oss{}, lowest.

Fig.~\ref{fig:brtrack}(b) shows the market test, which follows the same share through every round of the S1 markets, with the forced rounds shaded. The median share of each model stays at about two thirds, below the line in every round, so the shortfall persists in the market. Fig.~\ref{fig:brtrack}(c) shows the direction of the misses. Each dot places the median slope of one bidder against its median best-response slope, and 90\% to 100\% of the dots of each model lie above the dashed diagonal, at about three times the best-response slope. A lower bid would thus earn each of these bidders more and would also lower the price. Both patterns also hold in S2 and S3, where the models bid more than twice their best response. As the last two rows of Table~\ref{tab:decisions} show, the LLM bidders meet both conditions of H4, while Q-learning and the control meet only the second, so the competence test is what separates the classes. H4 is therefore supported for the LLM bidders.

\subsection{Determinants of the Price Level}
\label{sec:conditions}
Four conditions answer the second part of the research question. A higher bound raises the LLM prices in every setting. The market rules in the prompt lower them for bidders without memory. Memory raises them mainly for \nemo{}. More competent or different rivals lower them. As Table~\ref{tab:conditions} shows, the prices come closest to the equilibrium, at 1.4 to 2.2 times the ceiling, under the bound 400 with the rules and without memory.

A least-squares fit explains the logarithm of $\mu$ in the 390 homogeneous LLM runs of S1 by the model, the logarithm of the bound, the prompt, memory and the two-way interactions of the last three. It accounts for 85\% of the variance, and the multiple rises almost in proportion to the bound, with an elasticity for memoryless bidders of 0.8 under the rules prompt and 0.9 under the blind prompt, a little below that of the first bids. Under the bound 400, the LLM multiples fall to 1.4 to 4.6.

Without memory, the rules prompt gives the lower multiple for every model under every bound, while with memory the effect depends on the model. Memory raises the price of \nemo{} by three to four times under the rules prompt.

The two mixed markets run in S1, in five runs per case. As \oss{} bidders replace the \nemo{} bidders one by one, the multiple falls steadily, from 40 to 9. It halves once two entrants, at G2 and G1, can cover demand between them. A market of one LLM bidder at G2 and three trained Q-learners prices below the all-Q-learning market, whether the Q-learners are frozen or keep learning.

\section{Discussion}
\label{sec:discussion}

\subsection{Sources of the High Prices}
The two supported sources work together. The anchor sets where the LLM bidders start, at a share of the allowed range, and limited competence keeps them from correcting it, since none reaches its best response afterwards. The price thus starts high and stays high without any punishment of deviations. Without the rules, identical models also receive identical prompts and open at the same point, the midpoint of the range, so their bids are aligned from the first round without any communication. The outcome resembles collusion, but its cause differs.

The tests can detect punishment, so its absence for the LLM bidders is a finding. They find it for Q-learning and not for the control, which cannot punish. High prices also arise without punishment, as the control reaches near-cartel prices, like trial-and-error learning in Cournot markets \cite{huck2004through} and exploration failures in RL \cite{abada2023artificial}. In Bertrand duopoly, LLM pricing agents that observe rival prices and pass a monopoly test do respond to price cuts \cite{fish2024algorithmic}. Here rivals are observed only through the clearing price and the three models fail the competence test, so no punishment appears.

\subsection{Realism of the Price Levels}
The LLM multiples are large because the cap lies far above the costs, as in real markets. The bound of 4000 gives an offer cap of about 3850~EUR/MWh, close to the reference maximum clearing price of 4000~EUR/MWh in European day-ahead coupling \cite{acer2026hmmcp}. With four generators, a single zone and fixed demand, only the cap limits the price when bidders do not compete. Even Q-learning then prices several times above the equilibrium. The size of the multiple thus follows the cap. In S1, the cartel price is 44 times the ceiling under the bound of 4000 and 4.9 times under 400, and the LLM multiples fall with it. More bidders, price-responsive demand and active monitoring would narrow the range below the cap. What carries over to other markets is therefore the scaling, as LLM prices rise almost in proportion to the cap.

\section{Conclusions and Policy Implications}
\label{sec:conclusion}
This paper showcased that LLM bidders in a uniform-price electricity auction price far above the one-round Nash equilibrium, and they do so without strategic market power abuse or traces of tacit collusion. Under an offer cap close to the European day-ahead limit, their median prices reach 9 to 55 times the highest equilibrium price, against 6 to 10 times for Q-learning. The tests find neither a pivotal supplier nor learned punishment at work. Instead, the bidders open at a share of the allowed range and then bid more than twice their best response. A higher cap raises their prices, the market rules in the prompt lower them for bidders without memory, and more competent or different rivals lower them. These results have four implications for regulators and market designers.

First, passing the behavioural tests for tacit collusion does not imply competitive prices. Tests that look for punishment clear every LLM bidder in this study, although prices stay far above the equilibrium. Outcome metrics fill this gap. A market monitor can estimate the best-response share M6 from the submitted bids and cost estimates, which would flag the LLM markets of every scenario in this study.

Second, algorithmic bidders can be audited before they bid. A competence audit measures the share of its best-response profit that a bidder earns against fixed rivals. It is inexpensive, needs no data on rivals, ranks the three models in the reverse order of their market prices and would fit the notification and risk-control duties for algorithmic trading \cite{remit2024}. A bidder that passes it can still price high in the market, as the control does, so the audit complements the outcome metrics and the data-driven screens for collusion and withholding \cite{proz2026machine}.

Third, the offer cap acts as a price-setting parameter. LLM prices scale with it in every setting, and LLM bidders without the market rules open at half of it.
Thus, although the cap was traditionally designed with scarcity pricing and investment \cite{joskow2007reliability} in mind, modern cap design should also account for how learning bidders use the range below the cap.

Fourth, the mix of bidding algorithms matters. In this study, prices are highest when every generator uses the same model of low competence, and they fall as more competent or different bidders enter. Other studies add that mixing LLM and Q-learning agents breaks up collusion in Bertrand competition, while differences in model size stabilise it \cite{keppo2026fragility}, and that batteries sharing a bidding-software provider already bid in step in the Australian market \cite{eschenbaum2026shared}. The concentration of bidding algorithms among few providers therefore deserves attention.

\bibliographystyle{IEEEtran}
\bibliography{refs}

\end{document}